\documentclass[12pt]{iopart}

\expandafter\let\csname equation*\endcsname\relax
\expandafter\let\csname endequation*\endcsname\relax

\usepackage[utf8]{inputenc}
\usepackage[T1]{fontenc}

\usepackage{amsmath,amsfonts,amssymb,bm}
\usepackage[mathscr]{euscript}
\usepackage{physics}

\usepackage{graphicx}
\usepackage[table,dvipsnames]{xcolor}
\usepackage{tikz}
\usepackage{soul}
\usepackage{makeidx}
\usepackage{todonotes}

\usepackage[final,nopatch=footnote]{microtype}
\usepackage[numbers,sort&compress]{natbib}

\usepackage[colorlinks]{hyperref}
\hypersetup{
    colorlinks=true,
    linkcolor=NavyBlue,
    citecolor=ForestGreen,
    urlcolor=RoyalBlue,
    filecolor=Magenta,
    linktocpage=true
}

\def\bea{\begin{eqnarray}}
\def\eea{\end{eqnarray}}
\def\ba{\begin{array}}
\def\ea{\end{array}}

\def\la{\langle}
\def\ra{\rangle}

\makeatletter
\newcommand{\reqnomode}{\tagsleft@true}
\newcommand{\leqnomode}{\tagsleft@false}
\makeatother

\makeatletter
\def\@mkboth#1#2{}
\newlength\appendixwidth
\preto\appendix{\addtocontents{toc}{\protect\patchl@section}}
\newcommand{\patchl@section}{%
  \settowidth{\appendixwidth}{\textbf{Appendix }}%
  \addtolength{\appendixwidth}{1.5em}%
  \patchcmd{\l@section}{1.5em}{\appendixwidth}{}{\ddt}%
   }
\makeatother

\begin{document}
\title[Emergent Repulsion between RTP in 1D]{Emergent Repulsion between Run-and-Tumble Particles in One-dimension}
\author{Ritwick Sarkar$^{1,2}$\footnote{ritwicks@rrimail.rri.res.in}, Suchismita Banerjee$^{1,3}$\footnote{suchib.1993@gmail.com}, Urna Basu$^{1}$\footnote{urna@bose.res.in}}
\address{$^1$ S. N. Bose National Centre for Basic Sciences, Kolkata 700106, India}
\address{$^2$ Raman Research Institute, Bengaluru 560080, India}
\address{$^3$ Indian Statistical Institute, Kolkata 700108, India}

\begin{abstract}
   We study the dynamics of two attractively coupled Run-and-Tumble particles (RTP) moving in one dimension with different self-propulsion speeds. The emergent interaction between the particles is characterized through the stationary fluctuations of their separation. For harmonic coupling, we obtain the exact stationary distribution and show that the disparity in self-propulsion speeds gives rise to an effective interaction that can be strikingly different from the underlying attractive potential. To elucidate the physical origin of this emergent interaction, we identify three limiting regimes determined by the relative magnitudes of the persistence times of the RTPs and the relaxation time associated with the harmonic coupling. We show that, in the strong-coupling regime, the difference in self-propulsion speeds leads to an emergent repulsion. Remarkably, this repulsion is characterized by an effective potential that is qualitatively distinct from the underlying harmonic potential, exhibiting a minimum at a finite interparticle separation. Finally, numerical simulations of a system with anharmonic coupling demonstrate the robustness of this emergent repulsion beyond the harmonic case.
   
\end{abstract}

\maketitle
\tableofcontents

\section{Introduction}
\label{intro}

Active particle systems~\cite{bechinger_active_matter,romanczuk2012active,FODOR2018106}, due to their inherently nonequilibrium self-propelling dynamics, often show effective interactions that are strikingly different from their underlying coupling potentials~\cite{Liebchen_2022,aannurev-conmatphys-031214-014710,science.1230020,PhysRevLett.110.238301, PhysRevE.99.032605,PhysRevE.91.042310,10.1063_5.0348008,vfz5-k6jb}. Perhaps the most striking 
example of such an effective interaction is the propensity of the active particles to form aggregates irrespective of the underlying interaction being attractive~\cite{science.1230020, Ray_2024},  repulsive~\cite{PhysRevLett.121.098003, PhysRevLett.124.078001,PhysRevLett.110.238301} or purely aligning~\cite{PhysRevE.104.024130}. Such emergent attractive interactions are believed to play a central role in the unconventional collective behaviours observed in active particle systems.

Recently, it has been shown that the presence of dispersion in self-propulsion speed may give rise to an effective repulsive interaction among attractively coupled active Brownian particles~\cite{D5SM00137D,coupled_ABP_long_2025}. Such emergent repulsion can be characterized through an effective potential, which turns out to be qualitatively different than the underlying attractive one. This counter-intuitive effect also gives rise to novel spatial structures in many particle systems~\cite{dutta2026propulsion}. 
A natural question that arises here is how robust the emergent repulsion is. In particular, how does it depend on the self-propulsion mechanism?

In this work, we investigate the effective interaction between two attractively coupled Run-and-Tumble Particles (RTP), which is one of the most well-studied models of active motion~\cite{PhysRevLett.100.218103,solon2015active, Malakar_2018, rtp_in_trap, Basu_2020,PhysRevE.101.062120}. The effective interaction between one-dimensional RTPs has been studied extensively in the presence of exclusion interactions~\cite{slowman2016jamming,Slowman_2017,Metson_2023},  attractive potentials~\cite{PhysRevE.104.044103,HAHN2026104791}, as well as hardcore repulsive potentials~\cite{Das_2020,Hahn_2025}. However, in all these cases, the self-propulsion speeds of the particles are considered to be equal. Here, we focus on the role of diversity in self-propulsion speeds. The emergent interaction between the RTPs is characterized through an effective potential, extracted from the stationary separation distribution, which we compute exactly for the case of harmonic interaction. We identify three distinct regimes, namely the strong-coupling, moderate-coupling and weak-coupling regimes, depending on the competition between the coupling and persistence time-scales, each characterized by qualitatively different shapes of the separation distribution.  We find that the diversity in self-propulsion speeds indeed leads to an effective repulsion between the particles, which is most prominent in the strong-coupling regime.

The paper is organized as follows. In section~\ref{1d}, we introduce the model and derive the exact stationary distribution of the relative coordinate. Section~\ref{st_1} is devoted to the analytical characterization of the stationary distribution in one dimension in the presence of a thermal bath with different coupling regimes and obtain explicit expressions in the corresponding limits. Section~\ref{strong_athermal} focuses on the athermal scenario. In section~\ref{nl_coupling}, we coniser the case of  anharmonic coupling and numerically analyze the corresponding stationary distribution. Finally, we summarize our results and discuss their implications for emergent interactions in active systems in section~\ref{conclu}.

\section{Model}
\label{1d}

\begin{figure}[t]
    \centering
    \includegraphics[width=\linewidth]{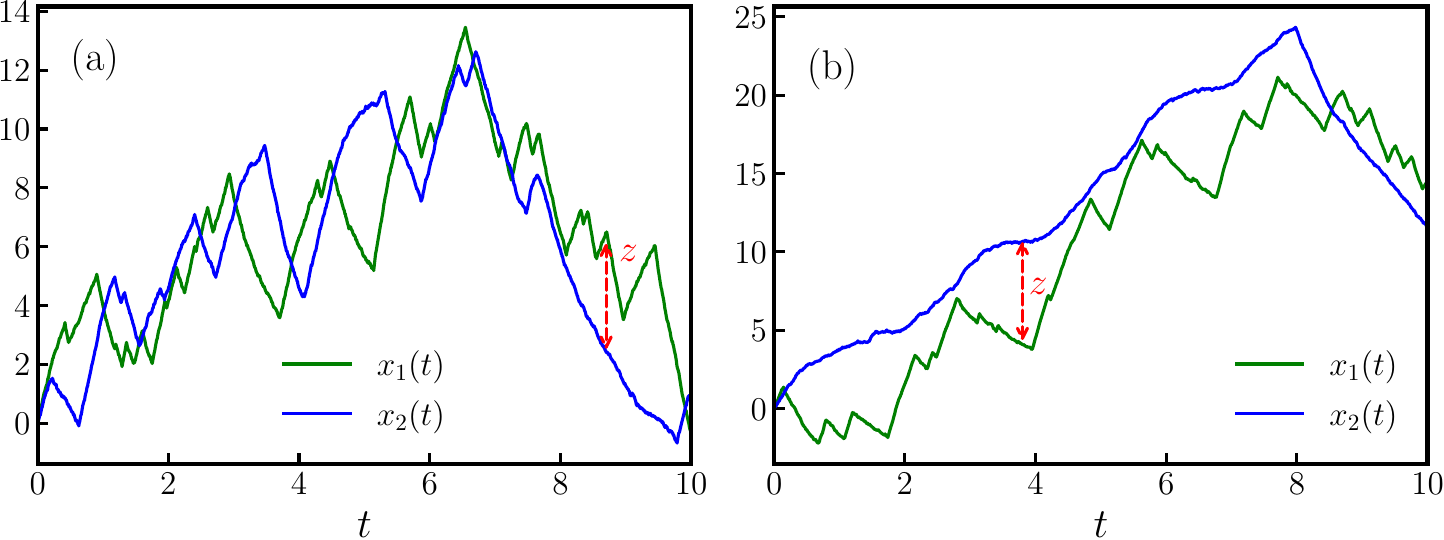}
    \caption{Typical trajectories of two coupled RTP obtained from numerical simulations for (a) $\alpha_2=2$ and (b) $\alpha_2=0.2$. The other parameters are fixed at $v_1=9$, $v_2=7$, $\alpha_1=5$, $\kappa=1$ and $T=0.05$. The relative separation $z$ is indicated by the red dashed arrows.}
    \label{fig:traj}
\end{figure}

We consider two Run-and-Tumble particles moving on a one-dimensional line with self-propulsions speeds $v_1$ and $v_2$. The positions $x_1$ and $x_2$ of these particles evolve according to the Langevin equations,
\begin{subequations}
\bea
\dot{x}_1(t)&=&-\kappa \left[x_1(t)-x_2(t) \right]+v_1 \sigma_1(t)+\sqrt{2T} \xi_{1}(t), \\
\dot{x}_2(t)&=&-\kappa \left[x_2(t)-x_1(t) \right]+v_2 \sigma_2(t)+\sqrt{2T} \xi_{2}(t). 
\eea 
\label{eq:model_1d}
\end{subequations}
Here $\sigma_1$ and $\sigma_2$ denote two independent dichotomous noises which alternate between $1$ and $-1$ with rates $\alpha_1$ and $\alpha_2$, respectively. Figure~\ref{fig:traj} illustrates typical trajectories of the two coupled RTPs for different values of $\alpha_1, \alpha_2$.

Since we are interested in characterizing the effective interaction between the particles, it is useful to recast the above equations in terms of the centroid $ R=(x_1+x_2)/2$ and the relative coordinate $z=x_1-x_2$.  From Eq.~\eref{eq:model_1d}, it is easy to see that the centroid undergoes a free active motion, 
\begin{align}
\dot R(t) = \frac 12 [v_1 \sigma_1(t)+ v_2 \sigma_2(t)] + \sqrt{T}\,\eta(t),
\label{eq:com}
\end{align}
where $ { \eta}(t)=[\xi_{1}(t)+ \xi_{2}(t)]/\sqrt{2}$ with $\la \eta(t) \eta(t') \ra = \delta(t-t')$.
On the other hand, the relative coordinate evolves according to,
\begin{align}
\dot{z}(t)=-2 \kappa z(t)+v_1 \sigma_1(t)-v_2 \sigma_2(t)+\sqrt{4 T} { \xi}(t),
\label{langevin_relative}
\end{align}
where ${ \xi}(t)=[\xi_{1}(t)- \xi_{2}(t)]/\sqrt{2}$ with $\la \xi(t) \xi(t') \ra = \delta(t-t')$. For $T=0$, the above equation corresponds to an Ornstein–Uhlenbeck~(OU) process~\cite{PhysRev.36.823} driven by two dichotomous noises, a special case of the system studied in Ref.~\cite{kalaj2026}.

%%%%%%%%%%%%%%%%%%%%%%%%%%%%%%%%%%%%%%%%%%%%%%%%%%%%%
%%%%%%%%%%%%%%%%%%%%%%%%%%%%%%%%%%%%%%%%%%%%%%%%%%%%%

Formal solution of Eq.~\eref{langevin_relative} can be expressed as,
\begin{align}
z(t)=u_1(t)-u_2(t)+w(t), \label{eq:z_def}
\end{align}
where we have defined,
\begin{align}
u_i(t) &=v_i\int_0^t ds\, e^{-2\kappa (t-s)} \sigma_i(s), \label{eq:ui_def}\\
{\rm and,}\quad w(t) &=\sqrt{4T}\int_0^t ds\, e^{-2\kappa (t-s)} \xi(s). \label{eq:w_OU}
\end{align}
Clearly, the random variable $w$ is independent of $u_1$ and $u_2$, since the noise $\xi(t)$ is independent of the telegraphic processes $\sigma_1(t)$ and $\sigma_2(t)$.

Our goal is to compute the stationary distribution $P(z)$ of the relative coordinate $z$ for different self-propulsion speeds in the presence and the absence of thermal noise. To this end, we first note that $u_i(t)$ is nothing but the formal solution of the Langevin equation,
\begin{align}
    \dot u_i(t) = -2 \kappa u_i(t) + v_i \sigma_i (t). \label{eq:ut}
\end{align}
Thus, $u_1(t)$ and $u_2(t)$ correspond to the positions of two independent one-dimensional RTPs in a harmonic trap of strength $2 \kappa$. The motion of a one-dimensional RTP in a harmonic trap has been studied extensively and the corresponding stationary position distribution is known exactly~\cite{rtp_in_trap,exactstationarystateddimensional,Basu_2020}. 
Using these results it is straightforward to see that 
in the stationary state, $u_i$ remains bounded and the corresponding distribution is given by,
\begin{align}
P_i(u_i)=
\frac{2^{1-2\gamma_i}}{a_i\,B(\gamma_i,\gamma_i)}
\left(1-\frac{u_i^2}{a_i^2}\right)^{\gamma_i-1},
~~ \text{with}~~
|u_i|\le a_i, ~~ \label{eq_trapped_single_rtp}
\end{align}
where we have defined,
\begin{align}
a_i=\frac{v_i}{2 \kappa},~~{\rm and}~~ \gamma_i=\frac{\alpha_i}{2 \kappa},  \label{def_ai_gammai} 
\end{align}
and $B(s_1,s_2)$ denotes the Beta function~\cite{DLMF}.

It is also clear from \eref{eq:w_OU} that  $w(t)$ corresponds to an Ornstein-Uhlenbeck process~\cite{PhysRev.36.823} at temperature $2T$,
\begin{align}
    \dot w(t) = - 2\kappa w(t) + \sqrt{4T}\, \xi(t). \label{eq:wt}
\end{align}
Correspondingly, the stationary distribution of $w$ is a  Gaussian,
\begin{align}
G(w)=\sqrt{\frac{\kappa}{2\pi T}}
\exp\left(-\frac{\kappa w^2}{2T}\right). 
\label{eq:gaussian_eta}
\end{align}
Using Eqs.~\eref{eq_trapped_single_rtp} and \eref{eq:gaussian_eta} along with Eq.~\eref{eq:z_def}, we compute the stationary distribution of the separation $P(z)$ as discussed in the next section.

%%%%%%%%%%%%%%%
\section{Stationary distribution}\label{st_1}
%%%%%%%%%%%%%%%%
The stationary distribution $P(z)$ of the relative coordinate $z$ [see Eq.~\eref{eq:z_def}] can formally be expressed as,
\bea
\fl \quad \quad P(z)=\int_{-a_1}^{a_1} du_1 \int_{-a_2}^{a_2} du_2 \int_{-\infty}^{\infty} d w \, \delta(z-u_1+u_2-w)\, P_1(u_1)P_2(u_2)G(w), 
\label{eq:Pz_conv_temp}
\eea
where $P_i(u_i)$ is given by Eq.~\eqref{eq_trapped_single_rtp}, and $G(w)$ is given by Eq.~\eqref{eq:gaussian_eta}. To compute $P(z)$ from the above equation it is convenient to first compute its characteristic function,
\begin{align}
 \tilde{P}(q) \equiv \int_{-\infty}^{\infty} dz \, e^{iqz} P(z) = \tilde P_1(q)\,\tilde P_2(-q)\,\tilde G(q),\label{eq_gen_pz}
\end{align}
where $\widetilde P_j(q)$ and $\tilde G(q)$ are the characteristic functions of $P_j(u_j)$ and $G(w)$, respectively. For the OU process \eref{eq:gaussian_eta} we have, $\tilde G(q)=e^{-Tq^2/2\kappa}$. Therefore using $\tilde G(q)$ and the characteristic function of a single RTP in a harmonic trap [see Eq.~\eqref{eq:ft_single_particle} in \ref{app_A}], the characteristic function of $P(z)$ can be written as, 
\begin{align}
\tilde P(q)=\exp{\left(-\frac{Tq^2}{2\kappa} \right)}
\prod_{i=1}^{2}
{}_0F_1\!\left(\gamma_j+\frac12;-\frac{q^2 a_j^2}{4}\right), 
\label{eq:aa}
\end{align}
where ${}_0F_1(s_1,s_2)$ the Confluent Hypergeometric function or Kummer’s function. To compute the  stationary distribution $P(z)$ we need to invert the Fourier transform,
\begin{align}
P(z) = \int_{-\infty}^\infty \frac{dq}{2 \pi} e^{-i q z} \, e^{-Tq^2/(2\kappa)} {}_0F_1\!\left(\gamma_1+\frac12;-\frac{q^2 a_1^2}{4}\right) {}_0F_1\!\left(\gamma_2+\frac12;-\frac{q^2 a_2^2}{4}\right).\label{eq_total}
\end{align}
The integral can be exactly evaluated by using the series expansion of ${}_0F_1$; see \ref{inversion_analytic} for the details. Finally, we arrive at,
\begin{align}
    P(z)=\frac{1}{2 \pi} \sqrt{\frac{2 \kappa}{T}} \sum_{\ell=0}^\infty\left(-\frac{v_2^2}{8\kappa T}\right)^{\ell}\frac{\Gamma(\ell+\frac12)\Gamma(\gamma_2+\frac12)}{\Gamma(\ell+1)\Gamma(\ell+\gamma_2+\frac12)}{}_1F_1\left(\ell+\frac12;\frac12;-\frac{\kappa z^2}{2T}\right)\cr
    \times \,{}_2F_1\left(-\ell,\frac12-\gamma_2-\ell;\gamma_1+\frac12;\frac{v_1^2}{v_2^2}\right),\label{sum_master_eq}
\end{align}
where $\gamma_j$ is defined in Eq.~\eqref{def_ai_gammai}. Here ${}_1F_1(a;b;z)$ and ${}_2F_1(a,b;c;z)$ are the Confluent hypergeometric function of the first kind~(or Kummer's function) and Gauss's hypergeometric function, respectively~\cite{DLMF}.

%%%%%%%%%%%%%
\begin{figure}[t]
    \centering
    \includegraphics[width=\linewidth]{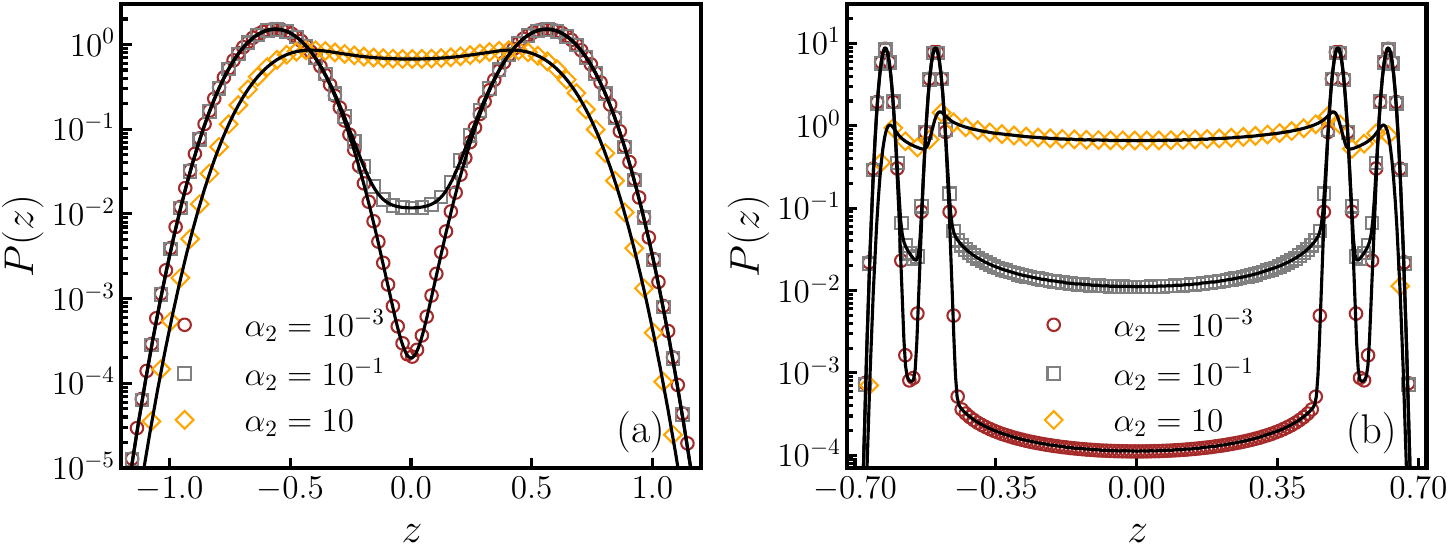}
    \caption{Stationary distribution $P(z)$ of the relative coordinate $z=x_1-x_2$, 
    for temperature (a) $T=10^{-1}$ and (b) $T=10^{-3}$, for different values of $\alpha_2$. The other parameters are fixed at $\alpha_1=0.001, \kappa=8, v_1=1$ and $v_2=9$. The symbols correspond to numerical simulations while the solid lines correspond the analytical predictions Eqs.~\eqref{sum_master_eq}-\eqref{numeric_master}.}\label{distribution_analytic_sum}
\end{figure}
%%%%%%%%%%%%%

Equation \eref{sum_master_eq} gives the exact stationary distribution for the relative coordinate $z$ in terms of an infinite series sum. Figure~\ref{distribution_analytic_sum}(a) compares the $P(z)$ obtained from numerical simulations with Eq.~\eref{sum_master_eq} evaluated by summing up to $\ell=60$ terms with $T=0.1$, which shows excellent agreement. The number of terms required for the series to converge increases as $T$ is decreased. For smaller values of $T$ it is more convenient to express $P(z)$ in an alternative integral form, which can be obtained using the integral representation of $J_n(z)$ [see Eqs.~\eqref{bessel_f01}-\eqref{integral_ft} in \ref{app_A} for details],
\begin{align}
P(z)=\sqrt{\frac{\kappa}{2 \pi^3 T}}\,\mathcal{N}\int_{-1}^{1}  dt_1 \int_{-1}^{1}\,dt_2 \exp\left[-\frac{\kappa}{2 T}\left(a_1 t_1 +a_2 t_2 +z\right)^2\right] (1-t_1^2)^{\gamma_1-1}(1-t_2^2)^{\gamma_2-1}. \label{numeric_master}
\end{align}
Here $\mathcal{N}$ is the normalization constant, given by,
\begin{align}
    \mathcal{N}=\frac{\Gamma(\gamma_1+\frac12) \Gamma(\gamma_2+\frac12)}{\Gamma(\gamma_1) \Gamma(\gamma_2)},\label{def_ns}
\end{align}
where $\Gamma(s)$ denotes the Gamma function~\cite{DLMF}. 
The stationary distribution $P(z)$ can be obtained for arbitrary values of the parameters by performing the integrals numerically. This is illustrated in Fig.~\ref{distribution_analytic_sum}(b) which compares $P(z)$ obtained using \eref{numeric_master} with that obtained from numerical simulations in the low temperature regime.

From Fig.~\ref{distribution_analytic_sum} it is clear that the shape of the separation distribution $P(z)$ can be very different depending on the values of the various parameters.
At small temperature $T$, $P(z)$ has a four-peaked structure
with the peak heights as the activities of the particles are decreased. On the other hand, the distribution crosses over to a double-peaked structure as the temperature is increased. These peaks eventually merge as the activities of the particles are decreased.  These changes in the shape of the distribution are governed by the interplay of three relevant time-scales in the system, namely, the activity time-scales $\alpha_1^{-1}, \alpha_2^{-1}$ and the relaxation time-scale $(2\kappa)^{-1}$ associated with the interaction  along with the temperature $T$. To physically understand the different shapes of the distribution, we focus on the three limiting scenarios:
\begin{enumerate}
    \item{\bf Strong coupling regime ($(\gamma_1, \gamma_2) \ll 1$)---} The strong coupling regime emerges when the coupling strength $2\kappa$ is much larger than the tumbling rates of both the particles.  Thus, in this regime, the relaxation time in the trap is much smaller compared to the typical time between consecutive tumbling events, which leads to a non-trivial stationary distribution of the separation coordinate $z$. In particular, we show that, the strong coupling regime is characterized by an effective repulsion between the particles when the self-propulsion speeds of the two particles are different.

    \item{\bf Moderate coupling regime ($\gamma_1 \ll 1 \ll \gamma_2$)---} 
    The moderate coupling regime corresponds to the scenario $\alpha_2 \gg 2 \kappa \gg \alpha_1$, i.e., when the tumbling rate of one particle is much larger compared to the coupling strength, which, in turn, is much larger than the tumbling rate of the other particle. In this regime, the binary system effectively reduces to a single RTP in a harmonic potential with a renormalized noise.

    \item{\bf Weak coupling regime~($(\gamma_1,\gamma_2) \gg 1$)---} Finally, when the tumbling rates of both the particles are much larger than the coupling strength,  the system is in the weak coupling regime. In this case, the typical fluctuations of the separation variable is similar to a passive particle in a harmonic trap with an effective temperature, leading to a Gaussian distribution.
\end{enumerate}

In the following we investigate the behaviour of the stationary distribution in these three scenarios separately. In particular, we focus on the emergent interaction between the two particles, and how the activity and thermal fluctuations affect it. 

\subsection{Strong-coupling regime}
\label{subsec:strong_coupling}

\begin{figure}[t]
    \centering
    \includegraphics[width=\linewidth]{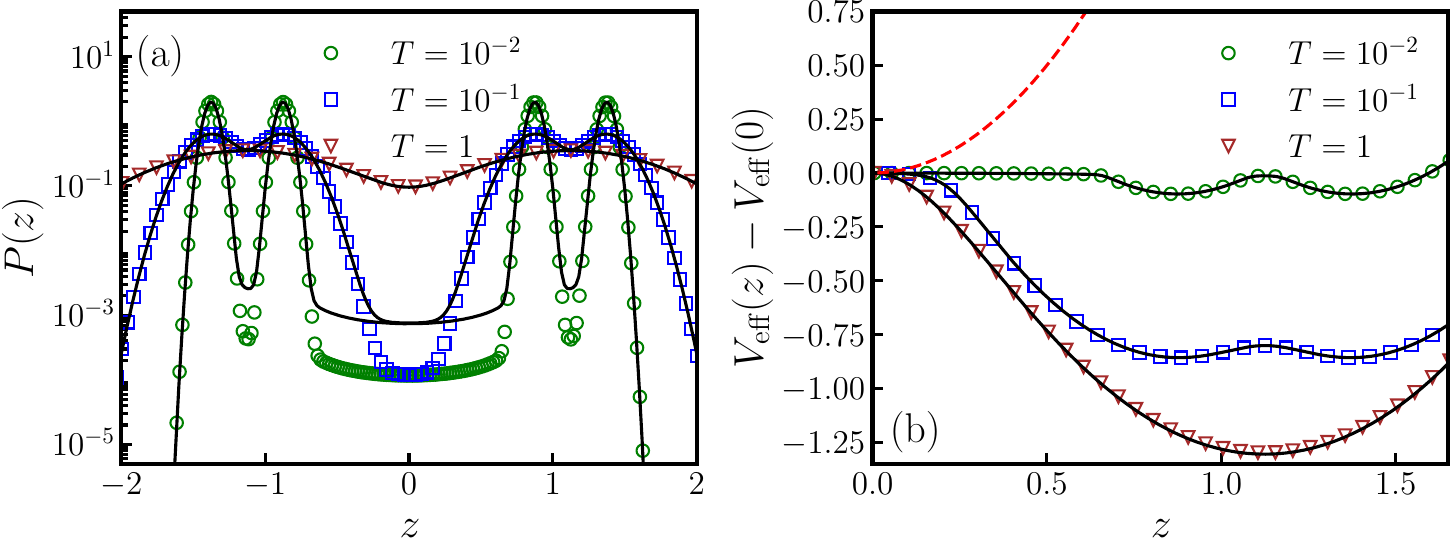}
    \caption{Strong coupling regime: Plot of (a) the stationary distribution $P(z)$, and (b) the effective potential for different temperatures $T$ obtained from the numerical simulations with the parameters $\alpha_1=\alpha_2=10^{-3}, \kappa=4$, $v_1=9$ and $v_2=2$. The black solid lines in (a) and (b) correspond to Eqs.~\eqref{total_dist} and \eqref{eff_pot_strong}, respectively. The red dashed line in (b) corresponds to the underlying harmonic potential $\kappa z^2/2$.
    }
    \label{fig:strong_coupling_potential}
\end{figure}

In the strong-coupling regime, the relaxation rate associated with the underlying harmonic interaction is much larger than the tumbling rates of both particles, i.e., $2\kappa \gg \alpha_1,\alpha_2$,
or, equivalently, $\gamma_i=\alpha_i/(2\kappa)\ll 1$.
Consequently, the relaxation time-scale associated with the interaction, $(2\kappa)^{-1}$, is much smaller than the typical time between two consecutive tumbling events of either particle. Thus, over the time during which the propulsion directions remain unchanged, the relative coordinate has sufficient time to relax under the combined action of the harmonic interaction and the instantaneous active forces. As we show below, this separation of time-scales is responsible for the characteristic multi-peaked structure of the stationary distribution observed in Fig.~\ref{fig:strong_coupling_potential}.

For simplicity, we first consider equal tumbling rates, $\alpha_1=\alpha_2=\alpha$, or equivalently $\gamma_1=\gamma_2=\gamma$.
Since $\gamma\ll1$, the stationary distribution can be perturbatively expanded in the small parameter $\gamma$. Retaining terms up to first order, we can write [see \ref{app_A}], 
\begin{equation}
    P(z)\simeq p_0(z)+\gamma p_1(z),
\label{total_dist}
\end{equation}
where
\begin{equation}
p_0(z)=\frac{1}{2\pi}\int_{-\infty}^{\infty}dq\,
e^{-\frac{Tq^2}{2\kappa}-iqz}
\cos a_1q\cos a_2q,
\label{eq:strong_P0_integral}
\end{equation}
and
\begin{equation}
p_1(z)=\sum_{\ell=1}^\infty -\frac{H_{\ell-\frac12}+\log{4}}{2 \pi\left(\frac12\right)_\ell  \ell!}\int_{-\infty}^{\infty}dq\,
e^{-\frac{Tq^2}{2\kappa}} \cos{qz}
\Big[\left(-\frac{a_1^{2}q^{2}}{4}\right)^{\ell}\cos a_2 q  + \left(-\frac{a_2^{2}q^{2}}{4}\right)^{\ell}\cos a_1 q \Big],
\label{eq:strong_P1_integral}
\end{equation}
where $H_\ell$ denotes the $\ell$-th harmonic number.

Closed forms of $p_0(z)$ and $p_1(z)$ follow directly from trigonometric identities and Gaussian Fourier integrals, 
\begin{equation}
p_0(z)=
\sqrt{\frac{\kappa}{8\pi T}}\,
e^{-\frac{\kappa z^2}{2T}}
\sum_{\sigma =\pm1}
\exp\left[-\frac{(v_1+\sigma v_2)^2}{8\kappa T}\right]
\cosh\!\left[\frac{(v_1+\sigma v_2)z}{2T}\right],
\label{first_order_dist}
\end{equation}
and
\begin{align}
p_1(z)&=\sum_{\ell=1}^\infty \frac{(-1)^{\ell+1}\sqrt{\pi}}{2^{3\ell+\frac12}\kappa^{2\ell}\ell! }\left(\frac{\kappa}{T}\right)^{\ell+\frac12}\left(H_{\ell-\frac12}+\log{4}\right)\left[v_1^{2 \ell} \Phi_\ell(v_2,z)+v_2^{2\ell} \Phi_\ell(v_1,z)\right],\cr {\rm where},~
\Phi_\ell(v,z)&={}_1F_1\left(\ell+\frac12,\frac12,-\frac{(v-2 \kappa z)^2}{8 \kappa T}\right)+{}_1F_1\left(\ell+\frac12,\frac12,-\frac{(v+2 \kappa z)^2}{8 \kappa T}\right).\label{second_order_dist}
\end{align}

Physically, $p_0(z)$ corresponds to the separation distribution for $\gamma=0$, i.e., when the orientations of the RTPs do not evolve with time. The structure of $p_0(z)$ already provides a useful intuitive picture of the strong-coupling regime. It corresponds to an equal-weight superposition of four Gaussian peaks, each with variance $T/\kappa$, centred at $\pm z_{\min}$ and $\pm z_{\max}$, where,
\begin{equation}
    z_{\max}=\frac{v_1+v_2}{2\kappa},
    \qquad
    z_{\min}=\left|\frac{v_1-v_2}{2\kappa}\right|.
\label{eq:zmin_zmax}
\end{equation}
denote the turning points of the Langevin equation~\eqref{langevin_relative} in the absence of thermal noise.
In this case, for $\gamma=0$, the separation coordinate $z$ deterministically populates only these points. The presence of the thermal noise gives rise to Gaussian peaks of width $\sim T$ around them. The correction $p_1(z)$ accounts for the leading redistribution of probability produced by a finite, although small, tumbling rate. The peaks broaden and eventually merge as the temperature $T$ is increased. 

The behaviour of $P(z)$ in the strong coupling regime is illustrated in Fig.~\ref{fig:strong_coupling_potential}(a) along with the results from the perturbative approach. The four-peaked structure of the separation distribution in the strong coupling regime is a direct consequence of the speeds of the particles being different ($z_\text{min} >0$) and is one of the main results of this work. To characterize how the emergent interaction differs from the underlying potential we next extract the effective potential between the particles.

%%%%%%%%%%%%%%%%%%%%%%%%%%%%%%%%%%%%%%%%%%%%%%%%%%%%%%%%%%%%%%%%%%%%%%%%%%
%%%%%%%%%%%%%%%%%%%%%%%%%%%%%%%%%%%%%%%%%%%%%%%%%%%%%%%%%%%%%%%%%%%%%%%%%%

\subsubsection{Effective potential}
\label{subsubsec:strong_effective_potential}

An intuitive way to characterize the emergent interaction between the particles in this nonequilibrium system is to define an {\it effective potential} that would yield the same stationary separation distribution $P(z)$ in an equilibrium system~\cite{slowman2016jamming, Seifert_2012, Marconi01092016, Pototsky_2012,to2014boltzmann, Ferrer_2024,PhysRevE.99.012145}, such that,
\begin{equation}
    P(z) \propto \exp\left(-\frac{V_{\rm eff}(z)}{T}\right),
\label{eq:effective_potential}
\end{equation}
The effective potential can be extracted from the stationary distribution as,
\begin{align}
    V_{\rm eff}(z)-V_{\rm eff}(0)=-T\left[\log{P(z)}-\log{P(0)}\right].\label{eff_pot_strong}
\end{align}
It should be noted that this effective potential is a statistical quantity reconstructed from the nonequilibrium stationary distribution and, in general, would depend on the temperature and activity parameters in a non-trivial way.

To understand how the emergent interaction differs from the underlying harmonic potential, we extract the effective potential from $P(z)$ in the strong coupling regime. This can be done numerically from Eq.~\eref{sum_master_eq} as well as from the simulation data. This is shown in Fig.~\ref{fig:strong_coupling_potential}(b) for different values of temperature; since the distribution is symmetric in $z$, it suffices only to look at $z\ge 0$. At low temperatures, there exist two minima, which correspond to the two well-separated peaks of the stationary distribution. With the increase in temperature, the two-minima structure crosses over to one with a broad minimum at a finite separation. The presence of the minima at some finite $z>0$ indicates that the particles are typically separated by a finite distance,  which is a direct signature of the repulsion emerging due to the heterogeneity in their self-propulsion speeds.  At sufficiently large temperature, the minimum shifts towards the origin, i.e., the thermal fluctuations destroys the repulsion~\cite{coupled_ABP_long_2025}.

The next natural question is what remains of this behaviour when the persistence of one of the two particles is reduced while that of the other particle remains large. This leads us to the moderate-coupling regime which we investigate in the next section.

\subsection{Moderate coupling regime}

We now consider the situation in which the two RTPs have widely separated tumbling time-scales. Specifically, the tumbling rate of one particle is much larger than the relaxation rate associated with the coupling, whereas the tumbling rate of the other particle is much smaller. This scenario, where $\alpha_1\ll 2\kappa\ll\alpha_2$, or equivalently, $\gamma_1\ll1\ll\gamma_2$, is referred to as the moderate coupling regime. This regime is qualitatively different from the strong-coupling case because the propulsion directions of the two particles no longer remain persistent on comparable time-scales. 

To understand the behaviour of the relative coordinate in this regime, we first note that in the limit of large flip rate $\alpha_2$  (and large self-propulsion speed), the dichotomous noise $\sigma_2(t)$ typically behaves like a white noise with effective strength $v_2^2/(2\alpha_2)$~\cite{PhysRevE.101.062120, coupled_ABP_long_2025}. 
Thus, in this regime, the effective equation of motion  of the relative coordinate can be written as,
\begin{align}
    \dot{z}(t)=-2 \kappa z(t)+v_1 \sigma_1(t)+\sqrt{4 \widetilde{T}} { \zeta}(t),
    \label{eq:langevin_moderate}
\end{align}
where the white noise $\zeta(t)$ combines the effects of $\sigma_2$ and the thermal noise, with the strength,
\begin{align}
\widetilde {T} = T + \frac{v_2^2}{4 \alpha_2}.
\end{align}
Equation~\eref{eq:langevin_moderate} describes the motion of a single RTP in a thermal bath of effective temperature $\widetilde{T}$. Physically, it implies that, in the moderate coupling regime, the original two-particle problem effectively reduces to a single persistent RTP in a harmonic trap subject to a renormalized noise strength. 

Position fluctuations of a one-dimensional RTP in an external potential has been studied in considerable detail~\cite{c51r-fmgw,sevilla2026,sun2026runandtumble}. For the sake of completeness and notational clarity, here we briefly discuss the stationary distribution of a one-dimensional RTP trapped in a harmonic potential. The formal solution of Eq.~\eqref{eq:langevin_moderate} can be expressed as [see Eqs.~\eqref{langevin_relative}-\eqref{eq:z_def}],
\begin{align}
    z(t)= u_1(t) + w(t),
\end{align}
where $u_1(t)$ follows Eq.~\eref{eq:ut} and $w(t)$ follows Eq.~\eqref{eq:wt} with $T$ replaced by $\widetilde T$. 

In the stationary state, $u_1$ follows the distribution~Eq.~\eqref{eq_trapped_single_rtp} and $w$ is a Gaussian variable with~Eq.~\eqref{eq:gaussian_eta} but the temperature $T$ is  replaced by $\widetilde T$. From the above equation, it is straightforward to write the stationary distribution of $z$ in a convolution form,
\bea 
P(z) = \sqrt{\frac{\kappa}{2 \pi \tilde T}} \int_{-a_1}^{a_1} P_1(u_1) \exp \left[-\frac{\kappa }{2\widetilde T} (z-u_1)^2 \right].  \label{eq:Pz_conv_mod}
\eea 
To perform this integration we recall that the Gaussian term in the integrand can be expressed as,
\begin{align}
  \exp \left[-\frac{\kappa }{2\tilde T} (z-u_1)^2 \right] = \exp(-\frac{\kappa z^2}{2 \tilde T}) \sum_{n=0}^{\infty}  H_n\left(\sqrt{\frac{\kappa}{2\tilde T}} z\right) \left(\frac{\kappa}{2 \tilde T}\right)^{n/2} \frac{u_1^n}{n!}, 
\end{align}
where $ H_n(x) $ denotes the Hermite polynomial of order $n$~\cite{DLMF}. Using the above equation along with Eq.~\eqref{eq_trapped_single_rtp} in Eq.~\eref{eq:Pz_conv_mod}, the integral over $u_1$ can be performed exactly, leading to,
\begin{align}
    P(z) = 2^{1-2 \gamma_1} \sqrt{\frac{\kappa}{2 \pi \tilde T}} \exp(-\frac{\kappa z^2}{2 \tilde T}) \sum_{m=0}^{\infty} \frac 1{(2m)!} \left(\frac{v_1^2}{8 \kappa \tilde T} \right)^m \frac{B(\gamma_1, m + \frac 12)}{B(\gamma_1, \gamma_1)} H_{2m} \left(\sqrt{\frac \kappa {2 \tilde T}} z \right).\label{mod_ex}
\end{align}
Note that the above result is the same one obtained in Ref.~\cite{sevilla2026}, translated to our notation.

%%%%%%%%%%%%%%%%%%%%%%%%%%%%%%%%%%%%%%%%%%%%%%
\begin{figure}[t]
    \centering   \includegraphics[width=\linewidth]{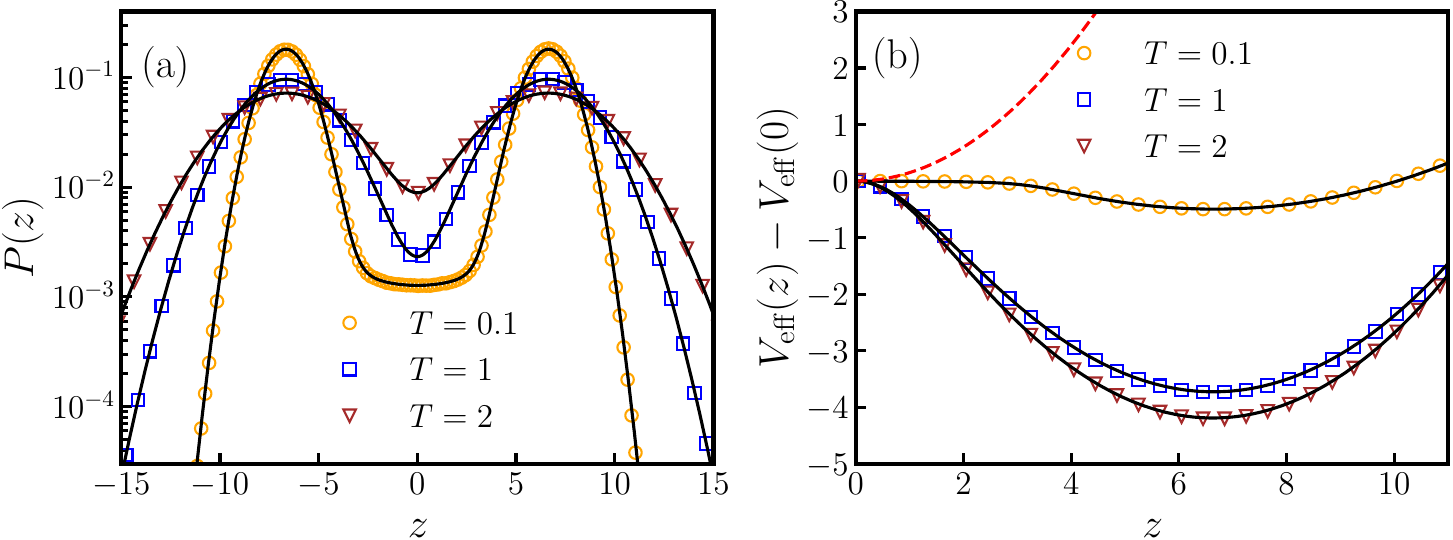}
    \caption{Moderate coupling regime: (a) Plot of the  stationary distribution $P(z)$ and (b) the corresponding effective potential $V_{\rm eff}$ for different values of temperature.  Here we have taken  $v_1=4,~v_2=10, \kappa=0.3$ with $\alpha_1=5 \times 10^{-3},$ and $\alpha_2=100$. The black solid lines in (a) correspond to Eq.~\eqref{mod_ex}, and in (b) correspond to Eq.~\eqref{eff_pot_strong} along with Eq.~\eqref{numeric_master}. The red dashed line in (b) corresponds to the underlying attractive potential $\kappa z^2/2$.}
    \label{fig:mod_coupling}
\end{figure}
%%%%%%%%%%%%%%%%%%%%%%%%%%%%%%%%%%%%%%%%%%%%%%

Figure~\ref{fig:mod_coupling}(a) compares the stationary distribution $P(z)$ in the moderate coupling regime obtained from the numerical simulations with the analytical prediction in Eq.~\eqref{mod_ex}. At low temperatures, the distribution has two peaks, separated by a valley around the origin. This is in contrast to the strong coupling regime where four peaks appear. As the temperature is increased the peaks broaden and the valley becomes a minimum.

The emergence of the repulsion in the moderate coupling regime is distinct from that in the strong coupling regime. As shown above, the equation of motion of the relative distance between the two RTPs reduces to the equation of motion of a single RTP in a harmonic trap. Harmonically trapped active particles accumulate near the trap boundary, where the active force balances the attractive force of the trap~\cite{solon2015active,abp_trap_2,abp_trap_3}. Therefore, the stationary distribution of the relative distance develops two maxima away from the origin. In this sense, the repulsion in the moderate-coupling regime arises due to the competition between persistent motion of the RTP and the harmonic potential. In contrast, the emergent repulsion in the strong-coupling regime is solely due to the difference between the self-propulsion speeds of the RTPs.
This difference is also apparent from the effective potential in the  moderate-coupling regime, which we investigate next.

\subsubsection{Effective potential}

The effective potential in the moderate coupling regime can also be extracted using Eq.~\eqref{eff_pot_strong} along with Eq.~\eqref{numeric_master}.
In Fig.~\ref{fig:mod_coupling}(b), the effective potential between the two RTPs is shown for different temperatures. 
For all three temperatures shown in Fig.~\ref{fig:mod_coupling}(b), the effective potential has a minimum at $z\neq0$, which corresponds to the maxima of the stationary distribution. 
The minimum shifts toward the origin as temperature increases, indicating the disappearance of the effective repulsion in the high-temperature regime.

The strong- and moderate-coupling regimes consequently both exhibit an effective repulsive interaction, but the structure of the stationary distribution and the mechanism underlying this behaviour are different. In the strong-coupling regime, both RTPs retain persistent propulsion directions over the relaxation time and the speed difference gives rise to the additional preferred non-zero separation $\propto |v_1 - v_2|$. On the other hand, the effective repulsion in the moderate coupling regime is nothing but the propensity of an active particle to stay away from the minimum of the confining potential [ref]. The emergent repulsion is expected to vanish in the weak-coupling regime, where we focus in the next section.

\subsection{Weak-coupling regime }

In the weak-coupling regime the activity time-scales of both the particles are much larger compared to the relaxation time-scale associated to the coupling, i.e., $(\alpha_1, \alpha_2 \gg 2\kappa)$. Thus, in this regime, the self-propulsion noise of both the RTPs 
can be effectively described as independent white noises with effective temperatures $v_i^2/(2 \alpha_i)$~\cite{PhysRevE.101.062120, coupled_ABP_long_2025}. Consequently, the effective Langevin equation describing the typical fluctuations of the relative coordinate can be written as [see Eq.~\eqref{langevin_relative}],
\begin{align}
\dot{z}(t)=-2\kappa z(t)+\sqrt{4 \bar{T}}\,\eta_{\rm eff}(t), ~~{\rm with,}~~\bar{T}=T+\frac{v_1^2}{4 \alpha_1}+\frac{v_2^2}{4 \alpha_2}.\label{Langev_weak}     \end{align}
Here $\eta_{\rm eff}(t)$ denotes a white noise with zero-mean and correlator $\la \eta_{\rm eff}(t) \eta_{\rm eff}(t') \ra = \delta(t-t')$.

From Eq.~\eqref{Langev_weak}, it is straightforward to see that in the weak coupling regime $\alpha_1,\alpha_2\gg\kappa$, the typical fluctuations of the relative coordinate $z$ is Gaussian with,
\begin{align}
P(z)=\frac{1}{\sqrt{{2 \pi \Sigma_{\rm W}^2(T)}}} \exp\left(- \frac{z^2}{2\Sigma_{\rm W}^2(T)}\right),~~
{\rm where}~~ \Sigma_{\rm W}(T)=\left(\frac{v_1^2}{4\kappa \alpha_1}+\frac{v_2^2}{4\kappa \alpha_2}+\frac{T}{\kappa}\right)^{\frac{1}{2}}.\label{weak_dist_temp}
\end{align}

It should be noted that the same result can be obtained by taking the large $\gamma_j$ limit in Eq.~\eqref{numeric_master}.  In this limit, we have [see \ref{app_A} for details],
\begin{align}
\tilde P_i(q)\simeq\sqrt{\frac{\gamma_i}{\pi}} \int_{-1}^1 dt_i \, \exp\left(-\gamma_i\,t_i^2-ia_i q t_i\right).
\end{align}
Using the above equation in Eq.~\eqref{numeric_master}, we get,    
\begin{align}
P(z)= \sqrt{\frac{\kappa \gamma_1 \gamma_2}{2 \pi^3 T}} \int_{-\infty}^{\infty} dt_1\int_{-\infty}^{\infty} dt_2\,\exp\left(-\gamma_1t_1^2-\gamma_2t_2^2-\frac{\kappa}{2 T}[a_1 t_1+a_2 t_2+z]^2\right).
\end{align}
Performing the integrals over $t_1$ and $t_2$ we arrive at Eq.~\eref{weak_dist_temp}.
Figure~\ref{fig:weak_coupling}(a) illustrates this Gaussian nature of $P(z)$ in the weak coupling regime for different values of the temperature $T$.

\subsubsection{Effective potential}

\begin{figure}[t]
    \centering
    \includegraphics[width=\linewidth]{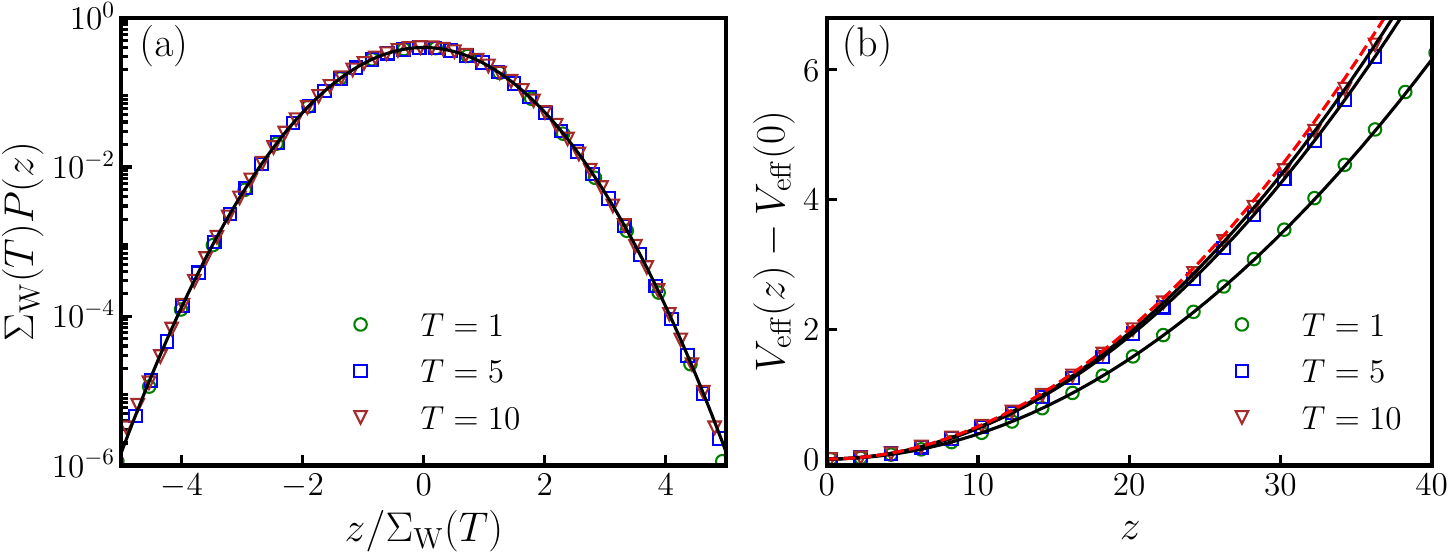}
    \caption{Weak coupling regime: (a) Plot of the scaled stationary distribution of the relative coordinate $z=x_1-x_2$, for different values of temperature. (b) Plot of the effective potential $V_{\rm eff}$ for different values of temperature. Here we have taken $\alpha_1=10,~\alpha_2=20, \kappa=0.01$, $v_1=2$ and $v_2=4$. The black solid lines in (a) correspond to the Gaussian distribution with zero mean and unit variance. The red dashed line and black solid lines in (b) correspond to $V(z)=\kappa z^2/2$ and Eq.~\eqref{weak_eff_potential}, respectively.}
    \label{fig:weak_coupling}
\end{figure}

The effective potential, as defined in Eq.~\eqref{eff_pot_strong}, can be explicitly obtained in the weak-coupling regime. From Eq.~\eref{weak_dist_temp}, it is straightforward to see that,
\begin{align}
V_{\rm eff}(z)-V_{\rm eff}(0)=\frac{T}{\bar{T}}\kappa z^2,
\label{weak_eff_potential}  
\end{align}
where $\bar{T}$ is defined in Eq.~\eqref{Langev_weak}. Thus, unlike the strong and moderate coupling regimes, the effective potential remains harmonic in the weak coupling regime, albeit with a temperature-dependent coupling constant $\frac{\kappa T}{\bar{T}}$. In the limit of large temperature $T$, the effective temperature $\tilde T \to 2T$, and consequently, the effective coupling constant approaches its bare value $\frac{\kappa}{2}$.  Figure~\ref{fig:weak_coupling}(b) illustrates the behaviour of the effective potential for different values of temperature $T$.

%%%%%%%%%%%%%%%%%%%%%%%%%%%%%%%%%%%%%%%%%%%%%%%%%%%
%%%%%%%%%%%%%%%%%%%%%%%%%%%%%%%%%%%%%%%%%%%%%%%%%%%

\section{Athermal scenario \texorpdfstring{$(T=0)$}{(T=0)}}
\label{strong_athermal}

In the absence of the thermal bath ($T=0$),  the Langevin equation for the time-evolution of the relative coordinate $z$ reduces to [see Eq.~\eqref{langevin_relative}],
\begin{align}
\dot{z}(t)=-2 \kappa z(t)+v_1 \sigma_1(t)-v_2 \sigma_2(t).
\label{langevin_T0}
\end{align}
It should be mentioned here that \eref{langevin_T0} is a special case ($K=2$) of an Ornstein-Uhlenbeck process driven by $K$ independent dichotomous noises. This process was studied in Ref.~\cite{kalaj2026} where the position distribution was expressed formally, in terms of the inverse Fourier transform of the characteristic function. In the following, we obtain an explicit expression for the position distribution in the strong coupling limit for our case ($K=2$) and investigate the nature of the emergent interaction in the absence of thermal noise.

From Eq.~\eref{langevin_T0} it is clear that for $T=0$ the fluctuations in the relative coordinate $z$ come only from the active noises $\sigma_1$ and $\sigma_2$. The boundedness of these noises imply that, for $T=0$, the separation $z$ is bounded in the regime $|z| \le (v_1+v_2)/(2\kappa)$. In this case one cannot use Eq.~\eref{sum_master_eq} directly to describe the stationary separation distribution. Instead we start from Eq.~\eref{eq:aa}, which for $T=0$ reads,
\begin{align}
\tilde P(q)=\prod_{j=1}^2\frac{2^{\gamma_j-\frac{1}{2}}\Gamma\left(\gamma_j+\frac{1}{2}\right)}{(a_j\,q)^{\gamma_j-\frac{1}{2}}}J_{\gamma_j-\frac{1}{2}}(a_j q)
\end{align}
Using the integral representation of $J_n(z)$, and performing the inverse Fourier transformation with respect to $q$,  we arrive at [see \ref{app_A} for details],
\begin{align}
P(z)
=
\mathcal{N}
\int_{-1}^{1} \frac{dt_1}{\sqrt{\pi}}\int_{-1}^{1} \frac{dt_2}{\sqrt{\pi}}
(1-t_1^2)^{\gamma_1-1}(1-t_2^2)^{\gamma_2-1}
\delta\left(z+a_1 t_1+a_2 t_2\right),
\label{comp_int1_1}
\end{align}
where $a_j$, $\gamma_j$ and $\mathcal{N}$   are defined in Eqs.~\eqref{def_ai_gammai} and \eqref{def_ns}, respectively. One integral can be performed immediately, which leads to [see \ref{temp_0_strong} for details],
\begin{align}
    P(z)=\frac{\mathcal{N}}{a_1 \pi}
\intop_{{\rm max}\left(-1,-\frac{z+a_1}{a_2}\right)}^{{\rm min}\left(1,\frac{a_1-z}{a_2}\right)} dt_2
\left[1-\left(\frac{z+a_2 t_2}{a_1}\right)^2\right]^{\gamma_1-1}(1-t_2^2)^{\gamma_2-1}.\label{eq:ap_c2}
\end{align} 
The above integral can be evaluated exactly and leads to an explicit expression for the stationary distribution [see \ref{temp_0_strong} for details],
\begin{equation}
P(z)=
\begin{cases}
\mathcal{P}_{1}(z), & 0\leq |z|  \leq |a_2-a_1|,\\
\mathcal{P}_{2}(z), & |a_2-a_1|\leq |z| \leq a_2+a_1,\\
0, & |z| >a_2+a_1,
\end{cases}\label{strong_finite}
\end{equation}
where, for $a_2 >a_1$,
\begin{align}
\mathcal{P}_{1}(z)
& = \frac{1}{a_2 B (\gamma_2, \frac 12)} \left[1- \left(\frac{a_1 + z}{a_2}\right)^2 \right]^{\gamma_2 -1}
\cr
&\times 
F_1\!\left(
\gamma_1;1-\gamma_2,1-\gamma_2;2\gamma_1;
\frac{2a_1}{z+a_1-a2},\frac{2a_1}{a_2+a_1+z}
\right), ~~\text{and}, \label{piece_1} \\
\mathcal{P}_{2}(z)
& = \frac{(\gamma_1 + \gamma_2)}{2\pi a_1} B\left(\gamma_1+ \frac 12, \gamma_2 + \frac 12 \right) \left[1- \left(\frac{a_2-z}{a_1}\right)^2 \right]^{\gamma_1-1} \left[2 \left(1+\frac{a_1-z}{a_2}\right) \right]^{\gamma_2}\cr
& \qquad \times
F_1\Bigg(
\gamma_2;1-\gamma_1,1-\gamma_2;\gamma_1+\gamma_2;
\frac{a_2+a_1-z}{a_2-a_1-z},\frac{a_2+a_1-z}{2a_2}
\Bigg).\label{piece_2}
\end{align}
Here $B(u,v)$ denotes the Beta function and $F_1(a;b_1,b_2;c;z_1,z_2)$ denotes the Appell hypergeometric function of the first kind~\cite{gradshteyn2014table,picard1881extension,WolframAppellF1Integral}. 

Equation \eref{strong_finite} gives the exact stationary separation distribution at $T=0$, for arbitrary coupling strength. However, it is still useful to look at its behaviour in the different limiting scenarios.

\subsection{Strong-coupling regime}\label{st_athermal}
%%%%%%%%%%%%%%%%%%%%%%%%%%%%%%%%%%%%%%%%%%%%%%%%%%%%%%%%%%%%%%%%%%%%%%%%%%%%%%%%
\begin{figure}[t]
    \centering
    \includegraphics[width=\linewidth]{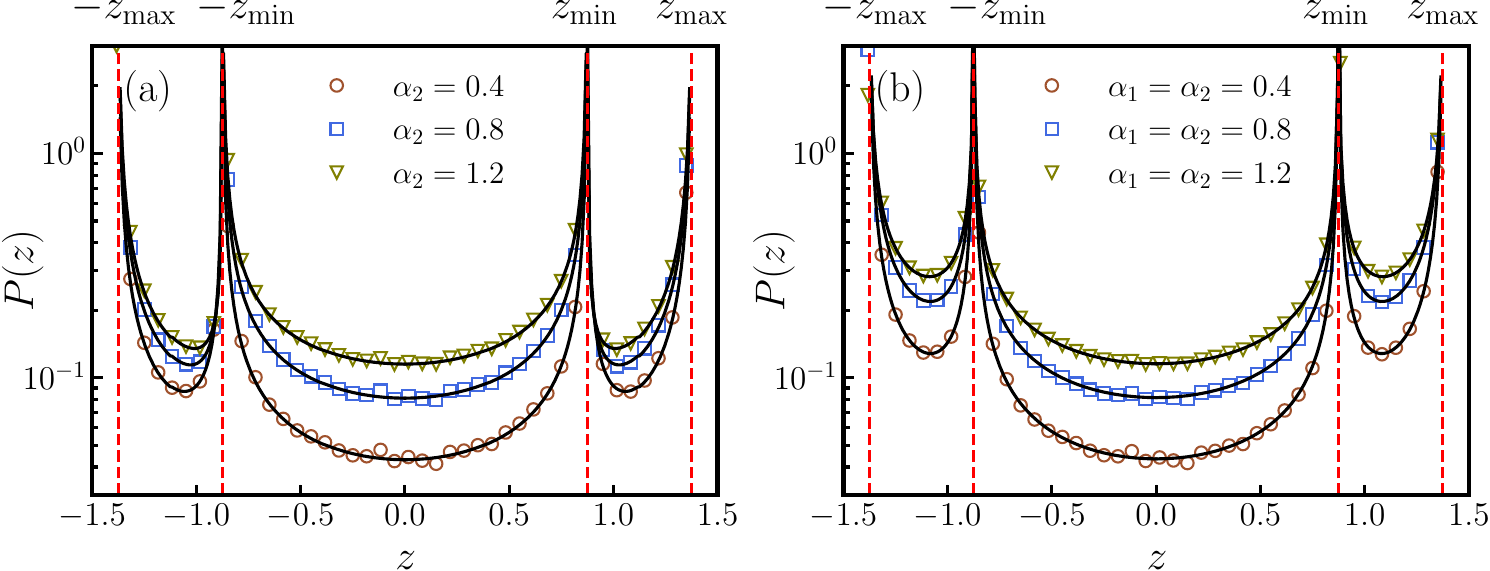}
    \caption{Athermal scenario: The stationary distribution in the strong coupling regime for (a) different flip-rates $\alpha_2 \ne \alpha_1$  and (b) equal flip-rates ($\alpha_2=\alpha_1$). For (a) $\alpha_1=0.2$ and the other parameters are fixed at $v_1=2$, $v_2=9$, $\kappa=4$ for both (a) and (b). The black solid lines correspond to Eqs.~\eqref{strong_finite}--\eqref{piece_2}.}
\label{fig:strong_coupling_absence_temp}
\end{figure}
%%%%%%%%%%%%%%%%%%%%%%%%%%%%%%%%%%%%%%%%%%%%%%%%%%%%%%%%%%%%%%%%%%%%%%%%%%%%%%%%
In the limit $\gamma\to0^+$, the single-particle weight appearing in Eq.~\eref{comp_int1_1} satisfies,
\begin{equation}
\lim_{\gamma\to0^+}
\frac{\Gamma\big(\gamma+\frac12\big)}{\sqrt{\pi}\,\Gamma(\gamma)}
(1-t^2)^{\gamma-1}
=\frac{1}{2}\left[\delta(t-1)+\delta(t+1)\right].
\label{eq:delta_limit}
\end{equation}
Substituting Eq.~\eqref{eq:delta_limit} into Eq.~\eqref{comp_int1_1} we get,
\begin{equation}
\lim_{\gamma_1,\gamma_2\to0^+}P(z)
=\frac{1}{4}
\sum_{\sigma_1=\pm1}
\sum_{\sigma_2=\pm1}
\delta\!\left(z+a_1\sigma_1+a_2\sigma_2\right).
\label{eq:athermal_delta_peaks}
\end{equation}
The four orientation combinations $(\sigma_1 = \pm 1, \sigma_2=\pm 1)$ therefore select the four quasi-static separations given by the turning point $z=\pm z_{\min},~{\rm and}~\pm z_{\max}$ [see Eq.~\eref{eq:zmin_zmax}].

For unequal propulsion speeds, $v_1\neq v_2$,  
the most probable configurations are therefore separated by a finite distance despite the attractive harmonic coupling. This provides the clearest signature of emergent repulsion in the strong-coupling regime. By contrast, when $v_1=v_2$, $z_\text{min}=0$; Eq.~\eqref{eq:athermal_delta_peaks} then contains a central delta peak of total weight $1/2$ and two outer peaks of weight $1/4$ each.

The delta-peak form in Eq.~\eqref{eq:athermal_delta_peaks} applies only in the strict limit $\gamma_1,\gamma_2\to0^+$. At finite tumbling rates, the region between the turning points also acquire finite weights, and the delta peaks are replaced by algebraic boundary accumulations separated by valleys.  Nevertheless, the distribution retains compact support, $|z|\leq z_{\max}$, because the active force is bounded and no thermal noise is present. 

Figure~\ref{fig:strong_coupling_absence_temp} illustrates the behaviour of $P(z)$ in the athermal scenario for different values of flip rates. Clearly, the distribution diverges at both $z=\pm z_\text{min}$ and $z=\pm z_\text{max}$. It is straightforward to show that the distribution shows an algebraic divergence $P(z)\sim (z_{\rm max}-z)^{\gamma_1+\gamma_2-1}$ as $z \to z_{\rm max}^-$. 
A similar divergence $
 P(z)\sim |z_{\rm min}-z|^{\gamma_1+\gamma_2-1}$ is also observed at the inner turning points $\pm z_\text{min}$ [see \ref{temp_0_strong}]. This power-law divergence with an exponent greater than $-1$ is also consistent with the results reported in Ref.~\cite{kalaj2026}. Clearly, for finite tumbling rates, the stationary distribution in the strong coupling range in the absence of thermal noise remains integrable as $\gamma_1+\gamma_2>0$.

%%%%%%%%%%%%%%%%%%%%%%%%%%%%%%%%%%%%%%%%
\begin{figure}[t]
    \centering
    \includegraphics[width=\linewidth]{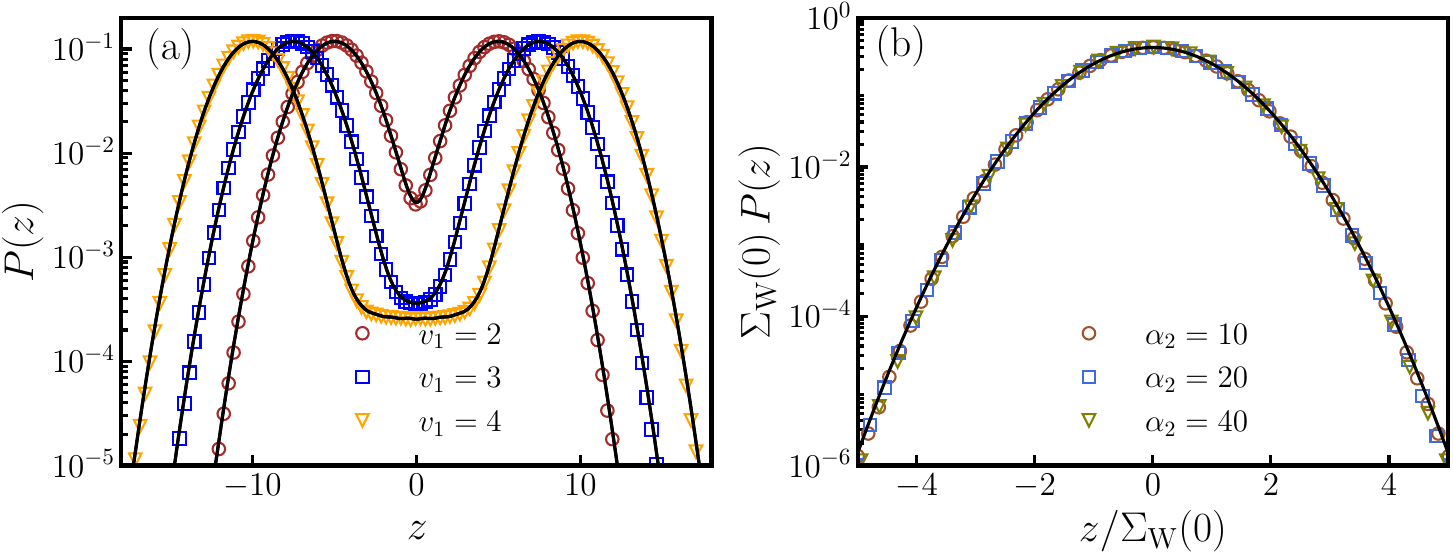}
    \caption{Athermal case: (a) Stationary distribution $P(z)$ in the moderate coupling regime for  different values of $v_1$. The other parameters are $v_2=15$, $\alpha_1=10^{-3}$, $\alpha_2=100,$ and $\kappa=0.2$. The black solid lines correspond to Eq.~\eqref{mod_atherm}. (b) The stationary distribution in the weak-coupling regime for different values of $\alpha_2$. The other parameters are (b) $v_1=2$, $v_2=4$, $\alpha_1=20$, and $\kappa=0.01$. The black solid line in (b) corresponds to the standard normal distribution.} \label{fig:mod_weak_athermal_coupling}
\end{figure}
%%%%%%%%%%%%%%%%%%%%%%%%%%%%%%%%%%%%%%%%%%%%%%

\subsection{Moderate-coupling regime} Similar to the $T>0$ scenario, the shape of the distribution changes qualitatively in the moderate-coupling regime, even for the athermal case. The simplest way to understand the separation distribution in the moderate-coupling regime in the absence of thermal noise is to put $T=0$ in Eq.~\eqref{mod_ex}. This immediately gives us,
\begin{align}
P(z) = 2^{1-2 \gamma_1} \sqrt{\frac{2 \alpha_2\kappa}{\pi v_2^2}} e^{-2 \alpha_2 \kappa z^2/v_2^2} \sum_{m=0}^{\infty} \frac 1{(2m)!} \left(\frac{v_1^2}{2 \kappa v_2^2} \right)^m \frac{B(\gamma_1, m + \frac 12)}{B(\gamma_1, \gamma_1)} H_{2m} \left(\sqrt{2\alpha_2 \kappa} \frac{z}{v_2} \right).\label{mod_atherm}
\end{align}

Figure~\ref{fig:mod_weak_athermal_coupling}(a) illustrates the behaviour of the separation distribution for different values of $v_1$. Similar to the moderate coupling case for $T>0$, the distribution has a bimodal shape even for the athermal case. As $v_1$ is increased, the width of the valley between the peaks broadens, indicating an increase of the typical distance between the particles.

\subsection{Weak-coupling regime}
The stationary distribution in the weak-coupling regime in the absence of the heat bath is nothing but the Eq.~\eqref{weak_dist_temp} with $T=0$. In Fig.~\ref{fig:mod_weak_athermal_coupling}(b), we have shown the scaled stationary distribution in the weak coupling regime for different $\alpha_2$ in the absence of a heat bath.

\section{Non-linear coupling} \label{nl_coupling}

In the previous section we have considered the simple case where the underlying coupling potential is harmonic. It is interesting to explore how the emergent repulsion is modified when the coupling potential is anharmonic. In this section we investigate the scenario when two RTP are coupled via a quartic potential  $V(z) = \frac 14 \kappa z^4$.

In this case, the positions of the particles evolve following the  Langevin equations,
\begin{subequations}
\begin{align}
\dot{x}_1(t)&=-\kappa [x_1(t)-x_2(t)]^3 +v_1 \sigma_1(t)+\sqrt{2T}\, \xi_{1}(t),\\
\dot{x}_2(t)&=-\kappa \left[x_2(t)-x_1(t) \right]^3+v_2 \sigma_2(t)+\sqrt{2T}\, \xi_{2}(t). 
\end{align}
\label{eq:model_anh}
\end{subequations}
where the parameters $v_1,v_2$ and $T$ have the same meaning as in Eq.~\eref{eq:model_1d}.

From Eqs.~\eref{eq:model_anh} it is clear that the motion of the centroid of particles remains unaffected by the non-linearity of the interaction, and is described by Eq.~\eref{eq:com}. On the other hand, the relative coordinate $z=x_1-x_2$ evolves following,
\begin{align}
\dot z(t) = -2 \kappa z^3(t) + v_1 \sigma_1 (t)- v_2 \sigma_2(t)+\sqrt{4 T} \xi(t). \label{eq:anh_z}
\end{align}
This non-linear equation cannot be solved explicitly, and hence we take recourse to numerical simulations to understand the emergent interaction. We first measure the distribution of the relative coordinate in the absence as well as in the presence of the thermal bath, and then extract the corresponding effective potential.

%%%%%%%%%%%%%%%%%%%%%%%%%%%%%%%%%%%
\begin{figure}[t]
    \centering
    \includegraphics[width=\linewidth]{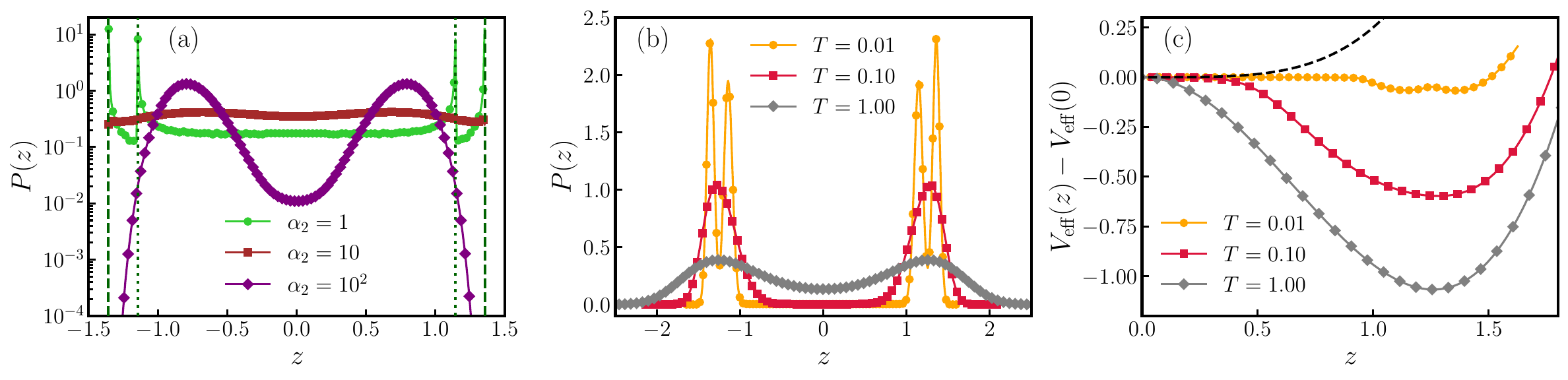}
    \caption{Non-linear coupling:  Stationary distribution (a) for different values of  $\alpha_2$ with $T=0$ and (b) for different values of temperature $T$ obtained from numerical simulations. The vertical dashed and dotted lines in (a)  indicate $z=z_\text{max}$ and $z=z_\text{min}$, respectively. 
    (c) Plot of the effective potentials corresponding to the distributions shown in (b). For (a) we have fixed $\alpha_1=10^{-2}$, whereas for (b) and (c), $\alpha_1=\alpha_2=10^{-2}$. The other parameters are fixed at $v_1=1$, $v_2=4$ and $\kappa=1$. The black dashed line in (c) corresponds to the underlying non-linear potential $V(z)=\frac{1}{4}\kappa z^4$.}
    \label{fig:anh_diff_T}
\end{figure}
%%%%%%%%%%%%%%%%%%%%%%%%%%%%%%%%%%%

We are particularly interested in the strong-coupling regime, since the emergent repulsion is expected to be most striking in this regime. We start with the athermal case $T=0$ first. As explained earlier, the strong-coupling regime emerges when the persistence time-scale is much larger compared to the relaxation time-scale in the trap. In the limit $\alpha_i \to 0$, i.e., when the persistence time $\tau \to \infty$, the relative coordinate deterministically reaches the turning points where $\dot z=0$, for the fixed values of $\sigma_1, \sigma_2$. For $T=0$, the turning points of \eref{eq:anh_z} correspond to $z=\pm z_\text{max}$ and $z=\pm z_\text{min}$ where, 
\begin{align}
    z_\text{max}=\left(\frac{v_1+v_2}{2 \kappa}\right)^{\frac13},\quad {\rm and}\quad z_\text{min}=\left(\frac{|v_1-v_2|}{2 \kappa}\right)^{\frac13}.
\end{align}
Similar to the harmonic case, for $T=0$, the distribution $P(z)$ is bounded in the region $|z| < z_\text{max}$, and diverges as $z \to \pm z_\text{max}^{-}$. It  also shows diverging peaks at $z= \pm z_\text{min}$ when the persistent time-scales of both the particles are large. The peaks broaden and merge as $\alpha_2$ is increased, eventually reaching a double-peaked shape, where the system behaves like a single active particle confined in a quartic potential at a finite temperature. This behaviour is illustrated in Fig.~\ref{fig:anh_diff_T}(a).

The four-peak structure at the large-persistence limit survives for $T>0$, although the peaks are smooth in this case; see Fig.~\ref{fig:anh_diff_T}(b). Notably, the presence of the anharmonicity in the interaction leads to an asymmetry in the heights of the peaks--the probability that the separation $z$ is near $\pm z_\text{max}$ appears to be larger than that near $z =\pm z_\text{min}$. As expected, the peaks broaden and merge, eventually leading to a two-peak shape as the temperature is increased. At even higher temperature a Boltzmann like distribution with a single peak at $z=0$ is expected, which is not shown here. 

The presence of the peaks near $z =\pm z_\text{min}$ for the anharmonic coupling indicates that the effective repulsion also emerges for anharmonic coupling potentials in the presence of self-propulsion speed diversity. As before, this repulsion can be characterized through an effective potential $V(z)$, which can be extracted from the $P(z)$ measured in simulations using Eq.~\eref{eff_pot_strong}. Figure~\ref{fig:anh_diff_T}(c) illustrates the effective potential for different temperatures. At low temperature, the effective potential has two minima at $z = \pm z_\text{min}$ and $z = \pm z_\text{max}$, indicating the emergent repulsion. 
As the temperature is increased the two minima merge which is equivalent to the moderate-coupling  scenario in the harmonic case.

\section{Conclusion}
\label{conclu}

In this work, we investigate the dynamics of two attractively coupled run-and-tumble particles moving in one dimension with different self-propulsion speeds, and demonstrate how the disparity in their motilities can fundamentally alter the nature of their effective interaction. By studying the stationary distribution of the interparticle separation, we have shown that an underlying attractive harmonic coupling can give rise to an emergent repulsion, with the effective potential exhibiting a minimum at a finite separation.

For harmonic coupling, we have obtained the stationary distribution exactly and identified three distinct limiting regimes that provide physical insight into the origin of this behaviour. These regimes are governed by the competition between the persistence times of the active particles and the relaxation time associated with the coupling. In particular, in the strong-coupling regime, the difference in self-propulsion speeds prevents the particles from remaining at close proximity, leading to an effective repulsive interaction even in the presence of an underlying attractive coupling. Numerical simulations with anharmonic coupling further demonstrate that this phenomenon persists for more general forms of attractive interactions.

For two harmonically coupled RTPs with equal self-propulsion speeds the stationary distribution of the interparticle separation was calculated in Ref.~\cite{PhysRevE.104.044103}. In the absence of thermal noise, this system can be mapped onto a three-state RTP in a harmonic trap~\cite{Basu_2020}. 
In the presence of diversity in self-propulsion speeds, however, such a reduction is no longer possible, giving rise to the strikingly different shapes of the separation distribution observed here.

Our results extend the emergence of effective repulsion from attractive interactions to run-and-tumble dynamics and provide a physical understanding of how differences in motility can generate such effective interactions. It is interesting to ask how the effective interaction changes in higher dimensions. Another open question is how the speed diversity changes the collective behaviour in a 
many-particle system~\cite{dutta2026propulsion} and the hydrodynamic description of interacting active systems~\cite{PhysRevE.111.024128,bhowmick2026}.

\section{Data availability statement}
The data that support the findings of this article are obtained from numerical simulations.

\section{Acknowledgment}

We thank F. J. Sevilla for an early exchange about a question in this direction. UB acknowledges support from the Anusandhan National Research Foundation (ANRF), India, under a MATRICS grant [No. MTR$/2023/000392$].

\appendix
\section{Characteristic functions}\label{app_A}

In this Appendix, we present the characteristic function for a single RTP for the two limiting cases of the small and large flip-rates. The final expression of the characteristic function for a single RTP in a harmonic trap can be written using Eq.~\eqref{eq_trapped_single_rtp} as,
\bea
\tilde{P}_j(q) \equiv \int_{-\infty}^{\infty} du_j \, e^{iqu_j} P(u_j)
={}_0F_1\,\left(\gamma_j+\frac12;-\frac{q^2 a_j^2}{4}\right),
\label{eq:ft_single_particle}
\eea
where ${}_0F_1(s_1,s_2)$ denotes the Confluent Hypergeometric function or Kummer’s function~\cite{DLMF}. For small flip-rate $\gamma_j\ll1$ (i.e., $\alpha_j\ll2 \kappa$), Eq.~\eqref{eq:ft_single_particle} can be rewritten by expanding the Hypergeometric function around $\gamma_j=0$ using,
\begin{align}
    {}_0F_1\,\left(\gamma +\frac12;-\frac{q^2 a^2}{4}\right)=\cos(a q)+\gamma \frac{\partial }{\partial \gamma}{}_0F_1\,\left(\gamma+\frac12;-\frac{q^2 a^2}{4}\right)\Bigg|_{\gamma=0}+\mathcal{O}(\gamma^2).
    \label{append_j}
\end{align}
The series representation of the Confluent Hypergeometric function is  
\begin{equation}
{}_0F_1(a,b)=\sum_{k=0}^\infty \frac{b^k}{(a)_k k!},\label{series_f1}
\end{equation}
where $(a)_k$ represents the Pochhammer symbol. Therefore, the second term of the Eq.~\eqref{append_j} can be written as,
\begin{align}
    \gamma \frac{\partial}{ \partial \gamma}\left[{}_0F_1\,\left(\gamma+\frac12;-\frac{q^2 a^2}{4}\right)\right]\Bigg|_{\gamma=0}=\gamma\sum_{\ell=1}^\infty (-1)^{\ell+1}\frac{H_{\ell-\frac12}+\log{4}}{\Gamma(2 \ell+1)}\left(\frac{q^2 a^2}{4}\right)^\ell.
\end{align}
Here $H_\ell$ is the $\ell$-th harmonic number. Thus, for a small flip rate $\gamma_j\ll1$, the characteristic function of the trapped RTP can be written as,
\begin{equation}
    \tilde{P}_j(q)= \cos{a_j q}+\gamma_j\sum_{\ell=1}^\infty (-1)^{\ell+1}\frac{H_{\ell-\frac12}+\log{4}}{\Gamma(2 \ell + 1)}\left(\frac{q^2 a_j^2}{4}\right)^\ell+\mathcal{O}(\gamma^2).\label{first_order}
\end{equation}

We can also approximate the characteristic function of a single RTP in a harmonic trap for large flip-rate $\gamma_j\gg 1$. To proceed, we need to use the following identities,
\begin{align}
{}_0F_1\left(n,-z\right)=\Gamma\left(n\right) z^{\frac{1-n}{2}}J_{n-1}(2 \sqrt{z}),~~{\rm and}~~
J_{n}(z)=\frac{\left(\frac{z}{2}\right)^{n}}{\sqrt{\pi}\, \Gamma\left(n+\frac12\right)}\int_{-1}^1 dt\, (1-t^2)^{n-\frac12} e^{-i t z},\label{bessel_f01}
\end{align}
where $J_n(s_1)$ is the $n$-th order Bessel function of the first kind~\cite{DLMF}. Using the above equations, the characteristic function $\tilde P_j(q) $ in Eq.~\eqref{eq:ft_single_particle} can be expressed as,
\begin{align}
\tilde{P}_j(q)=\frac{\Gamma(\gamma_j+\frac12)}{\sqrt{\pi}\,\Gamma(\gamma_j)} \,\int_{-1}^{1} dt_j\,  e^{-i a_j t_j q}\,(1-t_j^2)^{\gamma_j-1}
.\label{integral_ft}
\end{align}
For $\gamma_j\gg1$,  Eq.~\eqref{integral_ft} takes the following form,
\begin{align}
\tilde P_j(q)\simeq\sqrt{\frac{\gamma_j}{\pi}} \int_{-1}^1 dt_j \, e^{-\gamma_j\,t_j^2-i q\,a_j \, t_j}.
\label{weak_2}
\end{align}
Here we have used,
$
(1-t_j^2)^{\gamma_j-1}=\exp\big(\gamma_j\log{(1-t_j^2)}-\log{(1-t_j^2)}\big)
$.
As $t_j$ lies in the range $[-1,1]$, we can expand $\log{(1-t_j^2)}$ in  Taylor's series.  
Also, for large $\gamma_j \gg 1$, the limits of the $t_j$ integral can be extended over all space without losing the dominant contribution to the integral. Therefore, for $\gamma_j\gg1$, the characteristic function $\tilde{P}(q)$ can be expressed as,
\begin{align}
\tilde P_i(q)\simeq\sqrt{\frac{\gamma_j}{\pi}} \int_{-\infty}^{\infty} dt_j \, e^{-\gamma_j\,t_j^2-ia_j q t_j}=e^{-\frac{a_j^2 q^2}{4 \gamma_j}}.\label{high_flip}
\end{align}

\section{Exact computation of \texorpdfstring{$P(z)$}{P(z)}}
\label{inversion_analytic}

In this Appendix we provide the computational steps leading to the exact expression of $P(z)$ given in Eq.~\eqref{sum_master_eq}. Using the series representation of Kummer function given in Eq.~\eqref{series_f1} in  Eq.~\eqref{eq_total}, $P(z)$ can be expressed as,
\begin{align}
    P(z)=\frac{1}{2\pi}\sum_{n,m=0}^{\infty}(-1)^{m+n}\left(\frac{a^2_1}{4}\right)^n \left(\frac{a^2_2}{4}\right)^m \frac{\mathcal{A}_{m,n}(\gamma_1,\gamma_2) }{m!\, n!} \int_{-\infty}^{\infty} dq \,q^{2m+2n}\exp\left(-iq z-\frac{T}{2 \kappa }q^2\right),
\end{align}
with 
\begin{align}
    \mathcal{A}_{m,n}(u_1,u_2)=\frac{\Gamma\left(u_1+\frac12\right)\Gamma\left(u_2+\frac12\right)}{\Gamma\left(u_1 +m+\frac12\right)\Gamma\left(u_2 +n+\frac12\right)}.
\end{align}    
Performing the integral over $q$ we get, 
\begin{align}
    P(z)=\frac{1}{2\pi} \sqrt{\frac{2\kappa}{T}}\sum_{n,m=0}^{\infty}(-1)^{m+n}\left(\frac{a^2_1}{4}\right)^n \left(\frac{a^2_2}{4}\right)^m \frac{\mathcal{A}_{m.n}(\gamma_1,\gamma_2)}{m!\, n!}{}_1F_1\left(m+n+\frac12,\frac12,-\frac{\kappa z^2}{2 T}\right).
\end{align}
It is straightforward to perform a sum over one index, which leads to Eq.~\eqref{sum_master_eq} quoted in the main text.

\section{Athermal scenario}\label{temp_0_strong}

In this Appendix we provide the computational details leading to the stationary separation distribution for $T=0$, given by Eq.~\eref{strong_finite} in the main text. We start from Eq.~\eref{comp_int1_1}. The integral over $t_1$ can be immediately performed, leading to,
\begin{align}
    P(z)=\frac{\mathcal{N}}{a_1 \pi}
\int_{-1}^{1} dt_2
\left[1-\left(\frac{z+a_2 t_2}{a_1}\right)^2\right]^{\gamma_1-1}(1-t_2^2)^{\gamma_2-1}\Theta\left(1-\left|\frac{z+a_2 t_2}{a_1}\right|\right). \label{eq:Pz_t2}
\end{align}
It is clear from the above equation that the above integral is simultaneously bounded by the two regions, $-1\leq t_2 \leq 1$ and $-\frac{a_1+z}{a_2} \leq t_2 \leq \frac{a_1-z}{a_2}$. Hence, Eq.~\eref{eq:Pz_t2} reduces to Eq.~\eref{eq:ap_c2} in the main text.

Without loss of generality, we consider $a_2>a_1$ (i.e., $v_2>v_1$). To evaluate the integral in Eq.~\eqref{eq:ap_c2} explicitly, we look at the two regions, namely, $0\le z\le a_2-a_1$ and  $a_2-a_1\le z\le a_1+a_2$, separately. For $0\le z\le a_2-a_1$, Eq.~\eqref{eq:ap_c2} reduces to,
\begin{align}
\mathcal{P}_1(z)=\frac{\mathcal{N}}{a_1 \pi}
\int_{-\frac{z+a_1}{a_2}}^{\frac{a_1-z}{a_2}} dt_2
\left[1-\left(\frac{z+a_2 t_2}{a_1}\right)^2\right]^{\gamma_1-1}(1-t_2^2)^{\gamma_2-1}.\label{int_1}
\end{align}
On the other hand, for $a_2-a_1\le z\le a_1+a_2$, we have,
\begin{align}
\mathcal{P}_2(z)=\frac{\mathcal{N}}{a_1 \pi}
\int_{-1}^{\frac{a_1-z}{a_2}} dt_2
\left[1-\left(\frac{z+a_2 t_2}{a_1}\right)^2\right]^{\gamma_1-1}(1-t_2^2)^{\gamma_2-1}.\label{int_2}
\end{align}

To proceed further with the integral in Eq.~\eqref{int_1}, we used a variable transformation
$s=(a_2t_2+z+a_1)/2a_1$. This leads to,
\begin{align}
& \int_{-\frac{z+a_1}{a_2}}^{\frac{a_1-z}{a_2}} dt_2
\left[1-\left(\frac{z+a_2 t_2}{a_1}\right)^2\right]^{\gamma_1-1}(1-t_2^2)^{\gamma_2-1} \cr 
&= \frac{a_1 2^{2\gamma_1-1}[A_1(z) A_2(z)]^{\gamma_2-1}}{a_2^{2\gamma_2-1}}\int_0^1 ds\, s^{\gamma_1-1} (1-s)^{\gamma_1-1}\left(1-\frac{2 a_1 s}{A_1(z)}\right)^{\gamma_2-1}\left(1+\frac{2 a_1 s}{A_2(z)}\right)^{\gamma_2-1}, \cr 
& 
\end{align}
where we have defined $A_1(z)=a_2+a_1+z,$ and $A_2(z)=a_2-a_1-z$. Comparing the integral in the right hand side with the integral representation of the Appell function~\cite{WolframAppellF1Integral} given by,
\begin{align}
F_1(a;b_1,b_2;c;z_1,z_2)=\frac{\Gamma(c)}{\Gamma(a)\Gamma(c-a)}\int_0^1 dt  \, t^{a-1} (1-t)^{c-a-1}(1-t z_1)^{-b_1}(1-tz_2)^{-b_2},\label{appl_eq}
\end{align}
with $c>a>0$, we can express the stationary distribution in the region $0\leq z\leq a_2-a_1$ in terms of the Appell function, which is quoted in  Eq.~\eqref{piece_1} in the main text.

The stationary distribution in the region $a_2-a_1\le z\le a_1+a_2$ can be evaluated in a similar manner from Eq.~\eqref{int_2}. In this case, we use the substitution $s=(a_2t_2+a_2)/(a_1+a_2-z)$ which leads to,
\begin{align}
&\int_{-1}^{\frac{a_1-z}{a_2}} dt_2
\left[1-\left(\frac{z+a_2 t_2}{a_1}\right)^2\right]^{\gamma_1-1}(1-t_2^2)^{\gamma_2-1}\cr &=\frac{2^{\gamma_2-1}[A_3(z)]^{\gamma_1+\gamma_2-1}[-A_2(z)]^{\gamma_1-1}}{a_1^{2\gamma_1-2}a_2^{\gamma_2}}\int_0^1 ds\,s^{\gamma_2-1}(1-s)^{\gamma_1-1}\left(1-\frac{A_3(z)}{A_2(z)} s\right)^{\gamma_1-1} \left(1-\frac{A_3(z)}{2 a_2} s\right)^{\gamma_2-1},\cr
\label{dist_22}
\end{align}
where $A_3(z)=a_2+a_1-z$. The stationary distribution $\mathcal{P}_2(z)$ can now be expressed in terms of the Appell function by comparing Eq.~\eqref{dist_22} to \eqref{appl_eq}.  The final expression is given in Eq.~\eqref{piece_2} in the main text.

\subsection*{Behaviour of $P(z)$ near $z_\text{max}$ and $z_\text{min}$}\label{div_z_min}

To understand the behaviour of $P(z)$ near $z_{\rm max}$ let us consider the limit $z\to z_{\rm max}^-$ in Eq.~\eqref{piece_2}. In this limit $A_3(z)\to 0$ and Appell $F_1$ becomes unity. Therefore, near $z_{\rm max}$, $P(z)$ shows an algebraic divergence $\sim (z_\text{max}-z)^{\gamma_1+\gamma_2-1}$.

Next, to understand the behaviour of $P(z)$ as 
$z\to z_{\rm min}^+$, we consider the integral representation of the Appell function in Eq.~\eqref{piece_2}, which is given in Eq.~\eqref{dist_22}.  In the strong-coupling regime, $\gamma_1+\gamma_2<1$, the integral is dominated by the contribution around $s=0$. Let us substitute $x=-s A_3/A_2$, which modifies the integral as,
\begin{align}
   F_1\left(\gamma_2,1-\gamma_1,1-\gamma_2,\gamma_1+\gamma_2,\frac{A_3}{A_2},\frac{A_3}{2 a_2}\right)\simeq \left(\frac{-A_2}{A_3}\right)^{\gamma_2}\int_0^{\infty} dx\, x^{\gamma_2-1} (1+x)^{\gamma_1-1}.\label{f1_div}
\end{align}
Equation \eqref{f1_div} along with Eq.~\eqref{piece_2} confirms 
$P(z)\sim (z - z_\text{min})^{\gamma_1+\gamma_2-1}$. Using similar arguments, it can also be shown that for $z\to z_{\rm min}^-$, $P(z)\sim (z_\text{min}-z)^{\gamma_1+\gamma_2-1}$.

\bibliographystyle{iopart-num}
\bibliography{2_ref}
\end{document}